\documentclass[preprint]{vgtc}               

\graphicspath{{./}} 

\usepackage{times}                     

\usepackage{tabu}                      
\usepackage{booktabs}                  
\usepackage{lipsum}                    
\usepackage{mwe}                       

\usepackage{mathptmx}                  
\usepackage{xcolor}
\usepackage{tabularx}
\onlineid{1008}

\vgtccategory{Research}

\vgtcinsertpkg

\preprinttext{To appear in an IEEE VGTC sponsored workshop.}

\title{Practice improves performance with uncertainty visualization tasks}

\author{Benjamin T. Files\thanks{e-mail:benjamin.t.files.civ@army.mil} %
\and Laura R. Marusich\thanks{e-mail:laura.m.cooper20.civ@army.mil} %
\and Mark S. Dennison\thanks{e-mail:mark.s.dennison.civ@army.mil}}
\affiliation{\scriptsize DEVCOM Army Research Laboratory}

\abstract{
    Uncertainty visualization is an important tool for helping people make decisions based on estimates, predictions, and other sources of uncertain information. Designing and evaluating the extent to which different visualizations support optimal decision-making is an ongoing effort. In this short paper, we review evidence that purposeful practice with a visualization can substantially improve task performance, and that the rank ordering of task performance using visualizations can change before and after practice. Providing opportunities for practice might not always be practical in every application, but during evaluation it can be helpful to characterize how performance changes with practice to provide a fuller understanding of performance attributable to the visualization used.

    Distribution Statement A: Approved for public release; distribution is unlimited.
} 


\begin{document}


\firstsection{Introduction}

\maketitle

An important goal of information visualizations is to help people make decisions and judgements \cite{dimara_critical_2022}. When multiple sources of information are available, then we need to combine them somehow when making decisions or judgments. Appropriately combining different sources of information requires understanding the uncertainty associated with those pieces of information. Uncertainty visualizations address this need by showing uncertainty, but uncertainty visualizations do not always yield a veridical understanding of uncertainty \cite{padilla_review_2021}.

Improving the design of uncertainty visualization is promising, with some approaches yielding better or more normatively correct task performance than conventional visualizations in several contexts (e.g., \cite{hullman_hypothetical_2015, fernandes_uncertainty_2018, padilla_powerful_2020, wilkinson_dot_1999}). However, concern remains about the accessibility and interpretability of both novel and traditional uncertainty visualization methods. 

A substantial body of research has explored the relationship between uncertainty visualization and human decision-making performance in a variety of domains (for useful overviews, see \cite{hullman_pursuit_2019, Jena_Engelke_Dwyer_Raiamanickam_Paris_2020, Kamal_Dhakal_Javaid_Devabhaktuni_Kaur_Zaientz_Marinier_2021, Kinkeldey_MacEachren_Riveiro_Schiewe_2017, Matzen_Rogers_Howell_2023, Padilla_Kay_Hullman_2022, Tennant_Randall_2025}). This research includes work focusing on the performance of both domain experts (e.g., \cite{Riveiro_Helldin_Falkman_Lebram_2014}) and non-experts (e.g., \cite{Schneider_McDowell_Guttorp_Steel_Fleischhut_2022, Tak_Toet_Van_Erp_2015, Leffrang_Muller_2025}). Some work compares uncertainty visualization for experts vs. non-experts, primarily in terms of preferences (e.g., \cite{Aerts_Clarke_Keuper_2003, Scholz_Lu_2014}),  with a more limited body of work focused on decision-making performance (e.g., \cite{Nadav-Greenberg_Joslyn_Taing_2008, Kirschenbaum_Trafton_Schunn_Trickett_2014}).  Overall findings indicate that the visualization of uncertainty can be beneficial to performance in both populations, with some varied differences in the pattern of results between experts and non-experts. 

While the impact of expertise is often considered, most work in this area does not focus explicitly on the assessment of how decision-making performance using uncertainty visualizations might be expected to improve over time, and especially how that time course might differ for different visualizations.  For example, a number of studies do provide initial training blocks where participants practice until they reach a performance criterion (e.g., \cite{Nadav-Greenberg_Joslyn_Taing_2008}), or test blocks with trial-by-trial feedback over the course of many trials (e.g., \cite{marusich_uncertainty, Bisantz_Cao_Jenkins_Pennathur_Farry_Roth_Potter_Pfautz_2011a, Matzen_Howell_Trumbo_Divis_2023}), but the focus of the results is on the overall aggregate performance rather than on the potential performance improvements over time. These aggregate results provide numerous valuable insights for the effective use of uncertainty visualization, but here we suggest that there may be even more to gain by exploring practice effects explicitly.  

In this opinionated review, we look at practice as a promising approach to increasing interpretability and accessibility of uncertainty visualization. First, we define practice. Second, we summarize evidence of how practice improves task performance with uncertainty visualization. Third, we discuss opportunities and limitations to practice in practical applications and uncertainty visualization evaluation research. We hope that providing opportunities for users of uncertainty visualizations the opportunity to practice with those visualizations will lead to more interpretable and accessible decision support, helping people make decisions with a fuller understanding of relevant information.

\section{What is Practice}
Ericsson and colleagues \cite{ericsson_role_1993} characterize tasks leading to improvements in skill as having the following properties: It is a task done with motivation and intention to improve. It is a task of appropriate difficulty that accounts for existing knowledge and capability. Upon completing a unit of the task, the practicer immediately receives feedback informing them of the outcome of that unit. Finally, the same or a similar task is repeated.

Subsequently, different types of practice were characterized \cite{harwell_beyond_2021}, drawing a distinction among deliberate practice, purposeful practice, and naïve practice. Naïve practice is simple repetition of an activity, while purposeful and deliberate practice have the properties described above; the distinction is in the extent to which the practice activity is selected by a teacher or coach, vs. some other way to adapt task selection to the learner.

This definition of purposeful practice notably excludes much of the everyday use of uncertainty visualizations. Practical use of an uncertainty visualization is done with an intent to make some relevant decision, form some judgment, or update some belief, not with the specific intent of improving one’s skill at using that visualization. More acutely, feedback in real life settings is often vague, delayed, or entirely absent, and opportunities to do a substantially similar task at an appropriate level of challenge are rare.

The focus of literature following from Ericsson’s \cite{ericsson_role_1993} work is on long time frames (e.g., 10,000 hours) and elite levels of performance, but our focus is on the role of purposeful practice over much shorter time frames and how it might help develop any improvement in skills related to interpreting and accessing uncertainty visualization. The extent to which using an uncertainty visualization to make decisions, judgements, or update beliefs is a skill that improves with practice is an empirical question. Next, we review some examples of research with uncertainty visualization that begin to provide some answers to that question.

\begin{figure*}[tb]
    \centering 
    \includegraphics[width=5in]{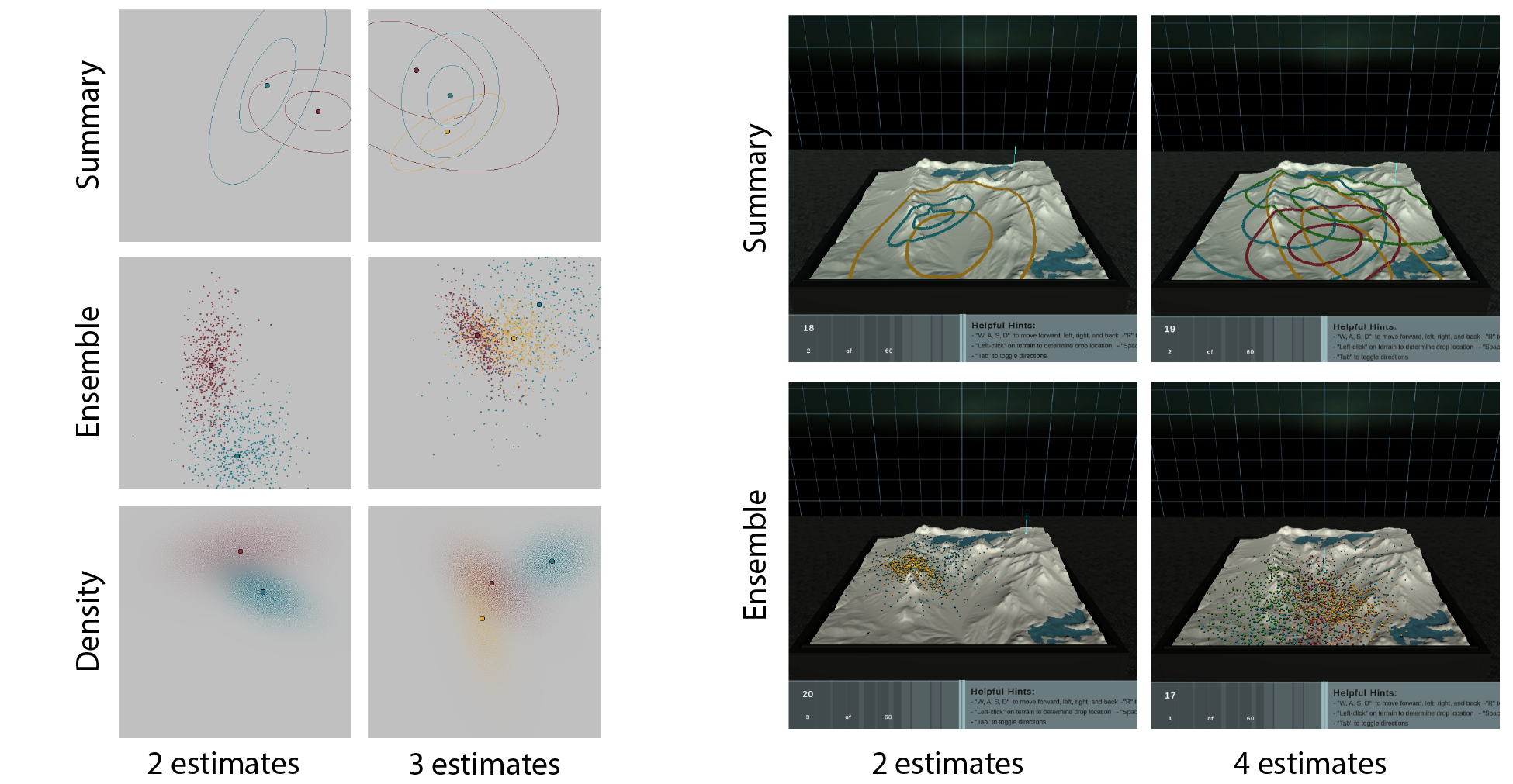}
    \caption{Stimuli used in \cite{kusumastuti_practice_2023, files_practice_2024}. Left, summary, ensemble, and density visualizations of 2 and 3 independent estimates of a location in a 2-d plane. Right, summary and ensemble visualizations adapted to a 3-d virtual sand table context with 2 and 4 independent estimates of a location.}
    \label{fig:stimuli}
\end{figure*}

\section{Practice improves task performance with uncertainty visualization}
Fernandes and colleagues \cite{fernandes_uncertainty_2018} used a decision-making task in a transit context. Participants were tasked with deciding when to arrive at a bus stop balancing rewards for going to the bus stop later, penalties for time spent waiting at the bus stop, and rewards for time spent at the destination. Participants were given bus arrival time forecasts presented in an assigned condition: one of six uncertainty visualizations, one of three text-based uncertainty displays, or a no-uncertainty control. Participants made the bus-arrival-time choice 40 times, and after each instance were shown feedback explaining what happened along with the reward or penalty. All participants viewed tutorials about their assigned visualization, and all participants completed three practice trials before the first experimental trial. Responses were analyzed in terms of the ratio between the expected value of a response to the expected value of the optimal response. These ratios were analyzed with beta regression using a logit link. 

To account for changes in performance over time, a linear effect of trial number was applied to both the mean and precision parameters of the beta distribution. Results focused on performance on the last trial, and therefore reflect learning due to practice over the course of the experiment, finding that quantile dotplots and a cumulative density function display resulted in the highest performance with the lowest variability. Posterior distributions of the slope parameters were not explicitly described, but figures illustrating performance over time show substantial effects of learning of up to 5 percentage point improvement. These figures also illustrate that the rank ordering of the effectiveness of visualizations at the first trial would differ from the rank ordering of the effectiveness of visualizations at the last trial.

\begin{figure*}[tb]
    \centering 
    \includegraphics[width=5in]{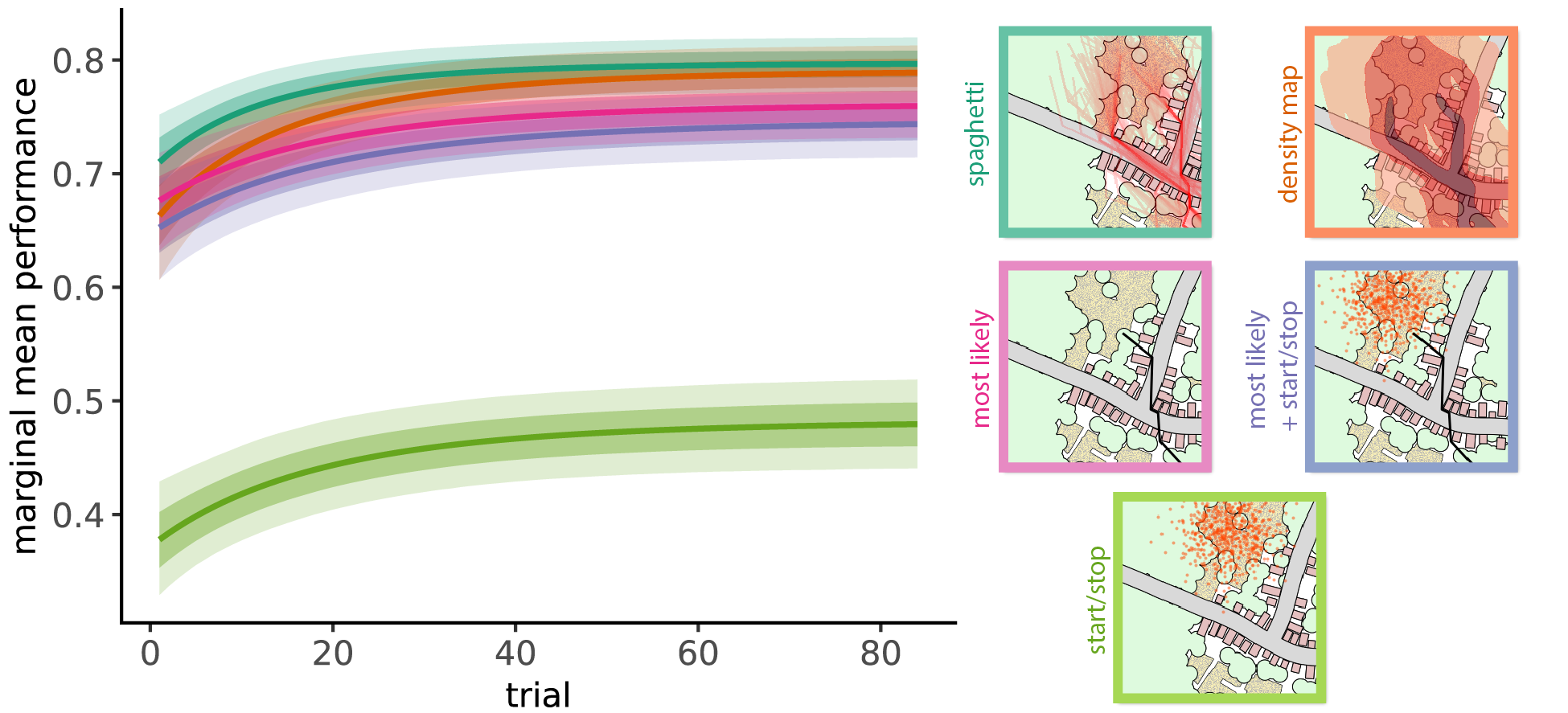}
    \caption{Results and visualizations used in forthcoming work from Files et al. Curves show expected marginal mean performance ratio, the expected average performance for an average participant on an average map. Darker and lighter shaded regions show central 66\% and 95\% credible regions, respectively. Color shows visualization condition, with examples of visualizations of the same subsection of a map.}
    \label{fig:trajectory}
\end{figure*}

Kusumastuti and colleagues \cite{kusumastuti_practice_2023} studied how practice affects performance on a task in which participants combined two or three visualized estimates to select a location in a 2-d plane (Fig. \ref{fig:stimuli}, left). Each estimate depicted a central location and the estimate’s uncertainty visualized with an ensemble scatter plot, a summary plot showing the central 50\% and 95\% bounds, or a density plot rendering probability density with color value. Participants were asked to respond by clicking on the image at the most likely true location given two or three independent estimates and their uncertainty. Participants did a pre-test and a post-test with all three visualizations with no feedback. In between tests, participants practiced with one visualization type (ensemble in Experiment 1, summary in Experiment 2) with feedback showing the best response location and evaluating accuracy, computed as the ratio between the likelihood at the response location to the maximum likelihood, as well as on response time. Response ratios were analyzed with beta regression and a logit link. Response times were analyzed as a truncated lognormal distribution.

The effects of practice were characterized as the difference between pre-test and post-test performance. Post-practice responses were faster and more accurate than pre-practice, with post-practice performance improving by about 10 percentage points and speeding by about 1.5s. Surprisingly, there is no pronounced effect of which visualization was used for practice, and the practiced visualization did not have substantially better performance than the non-practiced visualizations. Effects of practice with the ensemble visualization in Experiment 1 were similar to effects of practice with the summary visualization in Experiment 2, although relatively higher pre-test performance in Experiment 2 led to smaller differences in pre- and post-test performance. 

Performance gains due to practice were similar across visualizations, but they differed enough to affect the rank-ordering of the different visualizations. Following practice, the best performing visualization for two-source stimuli was the ensemble visualization, which was the worst-performing in the pre-test. In the three-source stimuli, the best performing visualization at post-test was the summary visualization, which was the worst in the pre-test. These findings highlight the importance of practice in visualization evaluation, but they also suggest that what is being learned during practice might have little to do with the visualization itself and more to do with the mechanics of task performance.

In a follow-up study with a similar paradigm, Files et al. \cite{files_practice_2024} further studied how practice with this abstract, 2-d task affected performance when doing the same underlying task but with a substantially different context. Participants were shown ensemble plots or summary plots on a virtual tabletop 3-d terrain model (Fig \ref{fig:stimuli}, right). The visualizations showed either two or four independent estimates of a location on the terrain. Participants were able to freely navigate the space over the model to obtain different views of the terrain and were asked to identify the most likely location given the estimates. After each trial, the best location was revealed, and participants received feedback on their response accuracy and speed. Prior to doing the 3-d task, participants were assigned to a practice condition. One third of participants did no practice, and the remaining two thirds did the same 2-d practice task used by Kusumastuti et al. \cite{kusumastuti_practice_2023}, with either the ensemble visualization or summary visualization.

To account for the effect of practicing the 3-d task, performance (accuracy and response time) was modeled with a beta regression and truncated lognormal regression, respectively, with the parameters changing according to an exponential learning function. Between-subjects analysis compared the performance of participants who practiced the  2-d task with the same visualization type as the 3-d, the different visualization type as the 3-d, or did not practice the 2-d task. The within-subjects analysis of changes in performance over time on the 3-d task revealed rapid, substantial performance improvements with practice on accuracy and response time for the simpler 2-estimate task but lower and time-stable performance on the 4-estimate task. The lack of performance improvement with practice on the 4-estimate task is notable. Selecting a difficulty level for practice is considered crucial for learning from practice \cite{ericsson_role_1993, harwell_beyond_2021}, and the 4-estimate task might have been too difficult.

Participants who practiced the 2-d task had similar accuracy on the 3-d task as those who did not practice, but participants who practiced the 2-d task responded much faster on the 3-d task, both initially and after practicing the 3-d task. For example, initial responses for 2-source ensemble stimuli were about 10s for those who did not practice the 2-d task, and about 6s for those who did. Taken together, these results show that practice with the 3-d task improved accuracy and response time, and a response time advantage transferred from the 2-d task to the 3-d task. While this transfer of response speed might reflect increased processing fluency, it could also have been a result of task demands or a desire to finish more quickly, but equivalent performance with dramatically increased speed is nonetheless indicative that some underlying skill improved as a result of practice.

In forthcoming work, Files et al. focus on the effects of practice on performance of participants using visualizations of predicted trajectories of a vehicle moving through a village-scale environment. For each of 84 maps, a sample of 600 predicted trajectories were generated by first sampling start and stop point from hand selected starting and ending regions on a naturalistic maps with simplified terrain, road networks, and buildings. A stochastic navigation routine then connected the start and stop points accounting for the navigation affordances of the map. In a web-based experiment, participants (N=256) were asked to choose a point on the map that maximized the chance the vehicle would pass through a small, fixed radius circle centered on that point.  Participants were assigned to one of five visualization conditions: A trajectory density map discretized to four density levels, a spaghetti plot showing all 600 trajectories with nonlinear alpha blending, a line plot showing only the one most likely trajectory, a scatter plot showing only the start and end points of the trajectories, and the one most likely trajectory along with the start and end points of all trajectories (Fig. \ref{fig:trajectory}).

Participant performance was evaluated as the ratio between the number of trajectories (out of 600) that intersected the participant’s response circle and the number of trajectories intersected by the best possible response. These ratios were modeled with zero-one-inflated beta \cite{ospina_inflated_2010} nonlinear regression using an exponential learning function on the mean, precision, zero-inflation, and one-inflation parameters, with random effects of visualization condition, participant, and map. After each trial, participants received detailed feedback visualizing the trajectories their response did intersect and trajectories their response did not intersect, along with the same visualizations for the best response. Feedback also included the response ratio score on which analyses were based.

Fig. \ref{fig:trajectory} shows expected marginal mean performance as a function of trial number for participants assigned to the five different visualizations. Results show that participant performance improved over the course of the experiment for all visualizations. By the end of the experiment, the density map and spaghetti plot were associated with better performance than the most-likely and most-likely with start/stop points, which were all far better than the start/stop points only visualization. The relatively worse performance of the start/stop only visualization is consistent with the expectation that the predicted vehicle trajectories are not so obvious and intuitive that knowing the distribution of start and stop locations is sufficient to do the task. Here, again, the rank order of visualizations by performance changed from the beginning of the experiment to the end. Setting aside the start/stop condition, the spaghetti plot had similar performance to the most-likely only visualization, and by the end it was similar to the density map as the best performing. This illustrates that experiments done only without practice or only after practice could come to different conclusions about the performance of these different visualization approaches.

\section{Discussion}
Having reviewed some relevant literature, we turn to some comments about limitations of practice and how and when characterizing the effects of practice might be integrated into uncertainty visualization evaluation.
\subsection{Is Practice Everything?}
No. Time spent practicing is not the only factor relevant to expertise \cite{hambrick_is_2020}. Individual differences in numeracy and other individual traits and characteristics have effects on visualization interpretation \cite{galesic_graph_2011}. While practice is not the only factor contributing to expertise, expert-level performance is not necessarily the only goal for uncertainty visualization, when any improvement can lead to better outcomes. Furthermore, compared to other factors (being talented, having advanced education), practice is far more accessible.

\subsection{Can we always require that users of uncertainty visualization practice first?}
Not always. In some contexts, users have time and motivation to improve their performance, and in those contexts it makes sense to provide access to practice. In other contexts, users might not have opportunity to practice, although if the decision they are making or judgement they are forming  is important to them in some way, then motivation to make better use of uncertainty visualizations might be a safe assumption. Even when we cannot require users to practice before confronting an uncertainty visualization, providing opportunities to practice could potentially lower the barrier to access.

Even when users cannot be induced to practice using an uncertainty visualization, formal evaluation of the visualization or system might be more complete by including practice in the evaluation. Knowing that one type of visualization better supports unpracticed users, while another better supports practiced users, could better inform expectations over a range of users, as well as inform the cost/benefit analysis of providing opportunities to practice.

\subsection{What is being learned?}
A cognitive framework of decision-making with visualizations \cite{padilla_decision_2018} identifies several cognitive processes involved in such a decision, starting with extracting the visual array and ending with a decision behavior. This framework encompasses both processes specific to the visualization, as well as those related to the decision task itself (task learning). Performance improvements with practice are likely attributable to some combination of visualization learning and task learning. The observation that the rank ordering of performance with different visualizations changes from before to after practice suggests that some amount of visualization-specific learning is happening, although it might also be the case that different visualizations support different amounts or rates of task learning. More work is needed to clarify which cognitive processes are being changed with practice.

\subsection{Challenges to incorporating feedback in visualization evaluations}
As described above, feedback is critical for performance improvement due to practice. Providing veridical feedback is only possible if the decision task is well-specified \cite{hullman_underspecified_2025}. In order to optimally learn from feedback, sufficient information must be provided to the decision-maker for them to fully understand the decision task (including the joint probability of the signal provided to the user and the underlying ground truth, as well as the utility function or scoring rule relating decisions and underlying ground truth to the value of a decision). In underspecified decision tasks, participant performance can be lowered due to various misunderstandings \cite{nobre_reading_2024} as well as deficiencies in the visualization being used \cite{hullman_underspecified_2025}. Practice with a well-specified task can improve understanding of the task to better isolate effects to those attributable to the visualization itself.

When effects of practice on decisions made using a particular visualization are of interest, then an additional challenge arises in characterizing learning over time. 
Historically, learning has been modeled using a power law relationship between time or trials and performance. Exponential learning and power law learning often have similar fits to experimental data, but exponential learning fits better to individual data vs. group average data \cite{heathcote_power_2000}.  For this reason, we favor the exponential learning function with hierarchical modeling of random effects of participants. The exponential learning function relates (positive) practice time $t$ to performance: $f(t)=p_{inf}-\delta e^{-\alpha t}$, with $p_{inf}$ representing the asymptotic performance after infinite practice, $\delta$ representing the difference between initial performance and asymptotic performance, and positive learning rate $\alpha$ representing the speed of learning. 

Fitting exponential learning functions to data involves nonlinear regression. Fitting individual learning curves is one possible approach, but we prefer to use hierarchical models that enable partial pooling of individual estimates. In a Bayesian context, samples from the posterior can be obtained using Markov chain Monte Carlo methods. Fitting exponential learning models with e.g., Stan, can be a bit tricky, due to the nonlinear relationships among $\alpha$ and $\delta$, such that the learning rate loses its meaning if $\delta$ approaches zero. When performance is relatively flat over time, then the $\delta$ parameter can be captured by the difference (likely due to random variability) between the first data point and the average performance, with $\alpha$ reaching unreasonably high values. The impacts of this kind of edge case can be mitigated with choices of priors that keep values of $\alpha$ at reasonable intermediate values.

Relative to modeling task performance as static, modeling task performance as changing increases the number of parameters to fit, increasing the amount of data required. Fitting time-varying curves requires statistical approaches that might be less familiar than those for static fitting. However, we believe the additional effort is worthwhile, since it enables conclusions about the suitability and effectiveness of a given uncertainty visualization, rather than potentially confounding an evaluation of a visualization with an evaluation of the task specification or the user’s understanding of the task.

\section{Conclusion}

In this short paper, we have discussed evidence that practice with feedback can change performance on tasks with uncertainty visualizations. Changes in performance over the course of an experiment can be large relative to differences in performance associated with different visualizations, and comparing performance before and after practice can alter the rank ordering of different visualization approaches. In recent work, Sarma and colleagues \cite{sarma_tasks_2024} argue that differences in visualization literacy can have similar impacts on task performance. The authors point to several misunderstandings \cite{nobre_reading_2024} participants might have that threaten the validity of a study’s conclusions. The authors recommend measures to reduce participants’ opportunities for misunderstanding, including piloting studies, providing carefully worded instructions, and incorporating a period of practice with feedback. With this paper, we add emphasis to that final recommendation, and we further recommend measuring how performance changes as a result of practice with feedback. By characterizing the effects and time-course of performance improvement due to practice, research can inform whether---and if so how much---practice can improve accessibility of uncertainty visualization to help people make more informed decisions.


\bibliographystyle{abbrv-doi}

\bibliography{refs}
\end{document}